\documentclass[conference,compsoc]{IEEEtran}
\usepackage{iftex}

\ifXeTeX
  \usepackage{fontspec}
\else
  \usepackage[T1]{fontenc}
\fi
\usepackage{graphicx}
\usepackage{booktabs}
\usepackage{tabularx}
\usepackage{amsmath}
\usepackage{xcolor}
\usepackage{listings}
\usepackage{url}
\usepackage{cite}
\usepackage{placeins}

\usepackage{xcolor}
\usepackage{listings}
\usepackage{tcolorbox}

\definecolor{CodeBackground}{HTML}{F5F5FF}
\definecolor{CodeBorder}{HTML}{7775D6}
\definecolor{CodeKeyword}{HTML}{176A94}
\definecolor{CodeComment}{HTML}{646B75}
\definecolor{CodeEmphasis}{HTML}{B84D16}

\lstdefinelanguage{SolidityExcerpt}{
  morekeywords={if,revert,bytes32,address,require,true},
  sensitive=true,
  morecomment=[l]{//},
  morestring=[b]"
}

\lstdefinestyle{bondedpaper}{
  language=SolidityExcerpt,
  basicstyle=\fontfamily{pcr}\fontsize{7.4}{9.2}\selectfont,
  keywordstyle=\color{CodeKeyword}\bfseries,
  commentstyle=\color{CodeComment},
  stringstyle=\color{CodeEmphasis},
  numbers=left,
  numberstyle=\fontfamily{pcr}\fontsize{6.5}{8}\selectfont
              \color{CodeComment},
  numbersep=6pt,
  stepnumber=1,
  numberblanklines=false,
  columns=fullflexible,
  keepspaces=true,
  showstringspaces=false,
  breaklines=true,
  breakatwhitespace=false,
  frame=none,
  tabsize=2,
  aboveskip=0pt,
  belowskip=0pt,
  captionpos=b,
  abovecaptionskip=6pt,
  belowcaptionskip=0pt,
  escapeinside={(*@}{@*)}
}

\lstdefinestyle{sol}{basicstyle=\ttfamily\scriptsize,columns=fullflexible,
  keepspaces=true,numbers=none,
  frame=tb,framerule=0.3pt,xleftmargin=2pt,escapeinside={(*}{*)}}

\newcommand{\ours}[1]{\textit{\textcolor{gray}{#1}}}
\newcommand{\grp}[1]{\par\smallskip\noindent\textit{#1}\par\nobreak}

\begin{document}

\title{Beyond Payment Checks: A Security Analysis of Fund Recovery in x402}
\author{
\IEEEauthorblockN{Jianyi Zhang and Jinxu Shi}
\IEEEauthorblockA{Beijing Electronic Science and Technology Institute}
}
\maketitle

\begin{abstract}
x402 lets software agents pay for web resources with on-chain transfers, but its guarantees end at settlement. Refunds, unused-balance returns, and merchant settlements depend on add-on recovery mechanisms that release held funds or require merchant or operator liquidity after disbursement. We model each recovery obligation by its amount, beneficiary, and funding source, and separately test whether the beneficiary was paid, whether a permitted path can pay it, and whether evidence verifies payment. Using documentation, source code, paired adverse and control executions, and paid interactions with live x402 services, we analyze 28 implementation and service paths across nine mechanism families. We identify four ways payment-level checks succeed while recovery fails or cannot be verified: (i)~\emph{Beneficiary binding}: a valid, replay-protected refund signature pays its submitter, then locks the buyer out, violating the prototype's documented rule. (ii)~\emph{Reserve protection}: after an authorized withdrawal, whole-claim refunds leave a buyer unpaid even when the pool's shortfall is smaller than the claim. (iii)~\emph{Path preservation}: captured refunds remain bound to a failing plugin, and a Solana program sends an unspent deposit to the treasury after the payer's token account is closed. (iv)~\emph{Attribution}: status and API responses misreport fund movement, and a finalized live-service transfer cannot be tied to the approved refund obligation. Recipient-bound claims, surplus-only withdrawals, and recreating accounts before distribution prevent or restore several of these outcomes. We derive four design requirements from these findings.
\end{abstract}

\section{Introduction}
Autonomous agents and paid APIs increasingly buy digital resources through web requests rather than checkout pages. The x402 protocol embeds blockchain payments in HTTP: a server answers a request with HTTP~402 and payment requirements, and the client retries with a signed payment payload~\cite{x402spec}. Visa and Artemis report roughly 109.6 million adjusted x402 transactions and \$15 million in adjusted volume from launch in May 2025 through their April~21, 2026 data snapshot; these totals exclude identified wash and test activity~\cite{visa}.

Settled blockchain transfers cannot be reversed by a platform. What happens \emph{after} payment commitment (refunding a buyer when a service fails, returning an unspent deposit, or paying a merchant its earned share) is therefore left to add-on mechanisms: escrow contracts, auth-capture flows, payment channels, batch settlement, and job escrow~\cite{x402spec,solbatch,commerce}. These mechanisms differ in a security-relevant way. Some release funds that a contract still holds; others require the merchant or operator to fund a new, compensating transfer. Each adds its own authorization rules, required participants, and off-chain components such as facilitators and settlement workers.

Recovery matters especially for agents. An agent that pays per request on-chain has no card issuer to reverse a charge, and a buyer, merchant, or auditor who wants to know whether a refund happened has only on-chain transfers and service responses to go on. If the code that is supposed to return funds pays the wrong party, cannot run, or leaves no evidence, the buyer's on-chain recourse is gone.

Consider a refund escrow in which the seller signs a claim that refunds the buyer. The signature is valid, single-use, and replay-protected. Yet if the contract pays whoever submits the claim, a third party who obtains the signature first is paid in full, and replay protection then locks out the buyer (\S\ref{sec:binding}). The signature check and replay protection both succeed; the recovery still fails.

Prior work secures x402 payment authorization, verification, and settlement~\cite{wang402,li402,ling402}, or verifies compensation and liquidity properties of protocol models~\cite{jiang,solvent,verx}. We instead evaluate recovery in implementations and live services, one obligation at a time.

\textbf{Approach.} We take the \emph{recovery obligation}, meaning a specific amount of a specific asset owed to a specific beneficiary from a specific funding source, as the unit of analysis. For each obligation we separate three properties: \emph{actual} recovery (the beneficiary was paid), \emph{executable} recovery (a permitted path can pay it), and \emph{verified} recovery (evidence links a payout to the obligation). We study eight x402 recovery implementations and two related contract systems, mainly through paired adverse and control executions that account for each funding pool at a checkpoint (Table~\ref{tab:coverage}), and add historical testnet records, paid interactions with three live x402 services, and a census of 389 x402 resources. Our research questions are:
\begin{itemize}
\item \textbf{RQ1 (Beneficiary binding).} Do recovery operations pay the entitled beneficiary when someone else submits the claim, and when approvals differ in which obligation and amount they authorize?
\item \textbf{RQ2 (Reserve protection).} Can authorized withdrawals leave too little backing to pay whole refund claims, and does execution order change which claims execute?
\item \textbf{RQ3 (Path preservation).} Do permitted recovery paths still execute and allocate funds as intended when components, participants, or account state change after commitment?
\item \textbf{RQ4 (Payment-to-payout attribution).} Can a payout be tied to the obligation it discharges using contract status, API responses, and transfers at live x402 services, and do services state recovery commitments at all?
\end{itemize}

\textbf{Findings.} Table~\ref{tab:summary} lists eleven findings in six systems and three live services. We judge each against what the system itself states in contract comments, README, specification, or refund policy (Table~\ref{tab:guarantees}), and classify it as a violation of a stated recovery guarantee (V), a missing guarantee for a property beneficiaries plausibly rely on (G), documented behavior with an adverse outcome (D), an inconsistent specification (S), or an undeterminable outcome (U). In each, a payment-level check succeeds while the recovery property it appears to secure fails or cannot be verified. The findings answer the four research questions in turn:
\begin{itemize}
\item \textbf{RQ1, beneficiary binding} (rows 1--5): \emph{authorized is not correctly paid.} BondedEscrow, the refund escrow in the example above, pays the submitter instead of the buyer, violating the prototype's documented refund rule (V). x402r lets parties other than the merchant trigger merchant-funded refunds (G), and because it does not consume a signed refund amount, an approval can be exceeded (U). Two further documented behaviors pay the wrong party or the wrong amount (D).
\item \textbf{RQ2, reserve protection} (row 6): \emph{withdrawal blocks whole refunds.} A Fortytwo administrator can withdraw principal that backs outstanding refunds. Because refunds pay only whole claims, a buyer can receive nothing even when the shortfall is smaller than the claim (G). ERC-8183 shows the same effect for conditional demand, where execution order decides which jobs execute.
\item \textbf{RQ3, path preservation} (rows 7--9): \emph{permitted is not executed or allocated as intended.} x402r binds captured refunds to their original plugin, so a plugin fault leaves them unexecutable and a replacement operator cannot reach them (G). In historical testnet records, Masumi's off-chain worker did not select a refund the contract authorized (G). Solana payment channels send a payer's unspent share to the treasury if the payer's token account is closed before distribution, under rules the project documents inconsistently (D, S).
\item \textbf{RQ4, payment-to-payout attribution} (rows 10--11): \emph{observations do not establish discharge.} x402r request status can report Denied after funds were returned (D). Of three live services, one shows a finalized transfer of the approved amount with no link to the obligation, so discharge cannot be verified (U). At a second, entitlement cannot be determined (U), and only the third supports verified discharge. Only one of 36 hosts states a refund promise in its checked material.
\end{itemize}

\textbf{Evidence of practical significance.} Every contract finding except Masumi's is reproduced in controlled local or forked executions of the project's code (evidence level E2), and the BondedEscrow, Fortytwo, ERC-8183, x402r plugin, and Solana findings have matched controls in which changing one condition removes the adverse outcome (Table~\ref{tab:coverage}). The Solana finding is present in deployed code: our tests ran program bytes identical to the program deployed on mainnet (evidence level E3). The Masumi finding comes from historical public-testnet records, and the live-service finding (row~11) from paid mainnet interactions. We have not verified the vulnerable configurations of the other rows in deployed contracts (E4), and we observed no exploitation or user loss (E5); BondedEscrow is a public refund prototype.

\textbf{Contributions.}
\begin{itemize}
\item A model of post-commitment recovery that separates actual, executable, and verified recovery for each obligation, a checkpoint ledger that keeps established liabilities apart from conditional demand, and a threat model spanning unprivileged submitters, privileged operators, component faults, and verifiers (\S\ref{sec:model}).
\item New recovery failures in six systems, each tied to the property it breaks and the guarantee it is judged against, demonstrated with paired adverse and control executions, together with interventions that prevent or restore several of them (Tables~\ref{tab:summary} and~\ref{tab:interventions}; \S\ref{sec:binding}--\S\ref{sec:exec}).
\item A verification analysis of contract status, API responses, and paid interactions with live x402 services, and a census of recovery commitments across 389 x402 resources (\S\ref{sec:verify}).
\item Design requirements for beneficiary binding, reserve protection, path preservation, and payment-to-payout attribution (\S\ref{sec:discussion}).
\end{itemize}

\section{Background}\label{sec:background}
\textbf{x402 payments.} A merchant protects an HTTP resource by declaring a payment scheme, network, asset, amount, and recipient address. A client requesting the resource receives HTTP~402 with these requirements, signs a payment payload, and retries. The resource server verifies and settles the payment directly or through an optional \emph{facilitator}, and then serves the response~\cite{x402spec}. Depending on the scheme, settlement can precede or follow service execution, and can be split across several on-chain operations. In the basic \emph{exact} scheme, a signed transfer authorization moves the full price to the merchant at settlement. Usage-based and batch schemes instead lock a deposit in a contract or channel and settle the consumed amount later, so part of the payer's funds stays under contract control after the request completes~\cite{solbatch}. Auth-capture schemes separate authorization from capture, so funds can be held and later captured, voided, or reclaimed~\cite{commerce}.

\begin{figure*}[t]
\centering
\includegraphics[width=\textwidth]{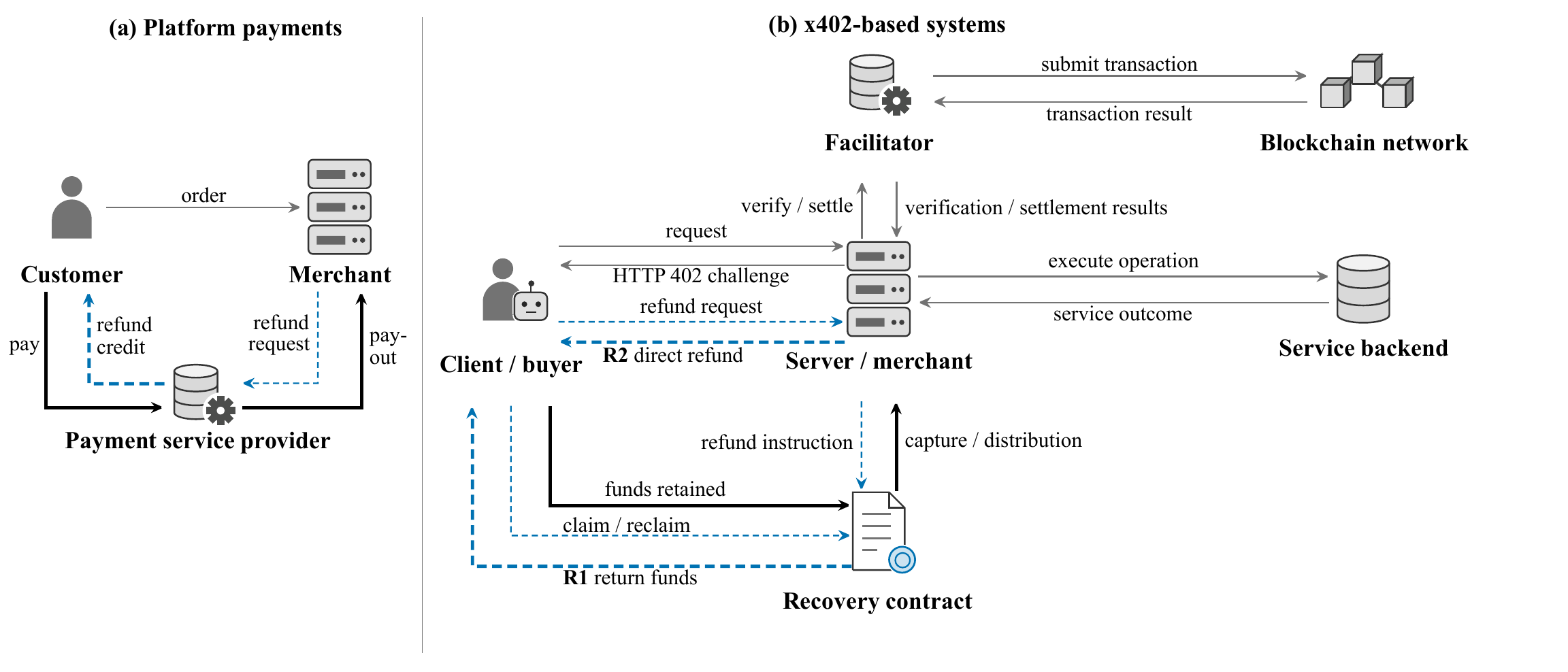}
\caption{Payment and recovery routes in (a)~platform payments and (b)~x402-based systems. R1 returns funds retained by a recovery contract; R2 is a direct refund after disbursement and needs a new authorized, funded transfer. The two routes have different funding sources and prerequisites (\S\ref{sec:model}).}
\label{fig:arch}
\end{figure*}

\textbf{Why recovery differs from conventional payments.} In platform payments (Fig.~\ref{fig:arch}a), a payment service provider holds the transaction record and refunds charges through its own workflow. In x402 (Fig.~\ref{fig:arch}b), the core protocol defines neither order management nor refunds. Recovery therefore takes one of two forms. (i)~\emph{Release of retained funds} (R1 in Fig.~\ref{fig:arch}b): a contract or channel that still holds the payer's principal returns unspent funds or pays the merchant its earned share through predefined operations. (ii)~\emph{Compensation after disbursement} (R2): once funds have reached the merchant, a refund is a new transfer that someone must authorize and fund, in the sense of a compensating transaction~\cite{sagas}. For example, an uncaptured authorization can be reclaimed from contract-held funds, whereas refunding a captured payment draws on the operator's balance and allowance~\cite{commerce}.

\textbf{Mechanism families.} We group the studied mechanisms by where recovery funds come from: retained payer principal (escrow timeouts, uncaptured authorizations, unspent channel deposits); retained funds awaiting distribution (batch settlement, job escrow, bonded pools); and external liquidity after disbursement (post-capture refunds, direct-payment refunds). Appendix~\ref{app:systems} lists twelve obligation types across nine families.

\textbf{Recovery stages.} Across families, recovery proceeds in three stages. First, the service outcome and the applicable rule determine whether an obligation exists, for whom, and for how much. Second, an authorized party (beneficiary, merchant, operator, evaluator, or an off-chain worker acting for one of them) executes a refund, claim, release, or settlement. Third, the transfer produces receipts, events, and application responses from which a beneficiary or auditor must infer what was paid and why. Recovery actions, beneficiary credits, and obligation records often reside in different components: a contract, a facilitator database, and a merchant's order system. \S\ref{sec:binding}--\S\ref{sec:verify} examine beneficiary binding, reserve protection, path preservation, and payment-to-payout attribution (RQ1--RQ4) across both routes in Fig.~\ref{fig:arch}b.

\section{Recovery Obligations and Threat Model}\label{sec:model}
\textbf{Obligations.} A recovery obligation $o$ names a beneficiary $b$, an asset $a$, an amount $v$ (written $v_o$ when several obligations share a pool), a funding source $f$, and an entitlement condition $e$ under the applicable rule (a contract, an agreement, or a recorded service decision). Entitlement must come from such a rule: a failed service does not by itself create a refund obligation, and escrowed funds that \emph{might} be refunded are conditional demand, not an established liability. We mark each candidate obligation \emph{established} when the rule and its trigger are supported by evidence, \emph{conditional} when a known prerequisite (e.g., an evaluator's rejection) has not occurred, \emph{disputed} when applicable sources disagree, and \emph{unknown} when the rule or business outcome is missing. Only established obligations enter liability totals; this prevents an escrow's entire remaining budget from being counted as money owed.

\textbf{Three properties.} For an established obligation, we judge separately:
\begin{itemize}
\item \emph{Actual recovery}: the beneficiary has received the asset, in full or in part, under the stated finality assumption.
\item \emph{Executable recovery}: from a given state, a permitted sequence of actions can discharge the obligation under stated funding, cooperation, and fault assumptions. A path that needs a merchant or evaluator to act is executable but not beneficiary-autonomous.
\item \emph{Verified recovery}: evidence links the obligation and original payment to a payout with the right recipient, asset, amount, and finality.
\end{itemize}
The three judgments answer different questions: an executable path need not be taken, and a beneficiary can be paid without evidence linking the payout to the obligation. Under the stated evidence and finality assumptions, verified full credit supports actual full recovery, but not conversely, so we record unverified credit as unknown rather than zero. Verification requires a link provided by the service or contract. A successful API response does not show who was paid, and a successful transaction does not show which obligation it discharges; similar amounts or timestamps cannot attribute a transfer to an obligation; unrelated transfers and separately charged fees do not count as credit; and a transfer covering several obligations must carry allocation metadata. For executability, one successful run demonstrates that a path exists, not that it progresses under every schedule, and a path that stalls within an observation window has not thereby failed permanently.

\textbf{Backing at a checkpoint.} For a funding pool holding asset $a$, let $O_a$ be its established obligations and $c_o(t)$ the credit beneficiary $o$ has received by time $t$. Outstanding liabilities and the net funding deficit are
\begin{align*}
L_a(t) &= \textstyle\sum_{o\in O_a}\max\bigl(v_o-c_o(t),0\bigr),\\
D_a(t) &= \max\bigl(0,\,L_a(t)-A_a(t)\bigr),
\end{align*}
where $A_a(t)$ is the pool's available balance. For conditional demand (amounts that become payable only after a future event, such as an evaluator's rejection), we instead report a \emph{scenario funding gap} $G_s=\max\bigl(0,\sum_{o\in S}v_o-A_a(t)\bigr)$ for the scenario $S$ in which every condition is met; $G_s$ is not a liability. For a fixed set of claims at the checkpoint, let $L_0$ be their total unpaid amount, $A_0$ the pool's initial available balance, $C$ the amount credited in a single attempted sequence, $B=L_0-C$ the unexecuted amount, and $R=A_0-C$ the residual. If this pool has no other inflows or outflows during the sequence, conservation gives $B=L_0-A_0+R$. Only when $L_0\geq A_0$ does this become $B=D+R$, with $D=L_0-A_0$ for established liabilities. For conditional claims, use the scenario gap $G_s=L_0-A_0$ under the same inequality, not an established-liability deficit. A residual can remain when whole transfers revert; the bound $R$ below each blocked claim requires that every claim was attempted and that the only reason for its failure was insufficient balance. We apply the decomposition only to the recorded shortfall sequences. We therefore report credited, blocked, and residual amounts separately (\S\ref{sec:backing}).

\textbf{Threat model.} We consider four actor classes. \textbf{A1}~An \emph{unprivileged third party} who can observe or obtain signed messages and submit transactions. \textbf{A2}~A \emph{privileged but not fully trusted} operator, administrator, or role holder acting within its on-chain permissions; beneficiaries rely on such parties not to impair recovery, but the contract may not enforce it. \textbf{A3}~\emph{Benign faults}: a reverting plugin, an unavailable participant, a stale off-chain worker, or a changed account state. \textbf{A4}~A \emph{verifier} (buyer, auditor, or dispute resolver) who sees only public chain data and service records. The classes locate different checks: A1 at payout binding, A2 at backing, A3 on the recovery path, and A4 at the evidence used to verify discharge. We trust the chain's consensus, finality, and token contracts, and we do not consider key theft from beneficiaries. We ask whether, under each actor's permitted actions, an established obligation can still be discharged to its beneficiary and verified.

An administrator who may withdraw funds is not thereby entitled to funds owed to beneficiaries. Several tested mechanisms call held funds escrow, but their rules for privileged withdrawals differ. An administrator key can be compromised, shared across tenants, or used mistakenly. Whether a contract confines such a party to surplus funds (reserve protection) is therefore a property of the recovery mechanism.

\begin{figure*}[t]
\centering
\includegraphics{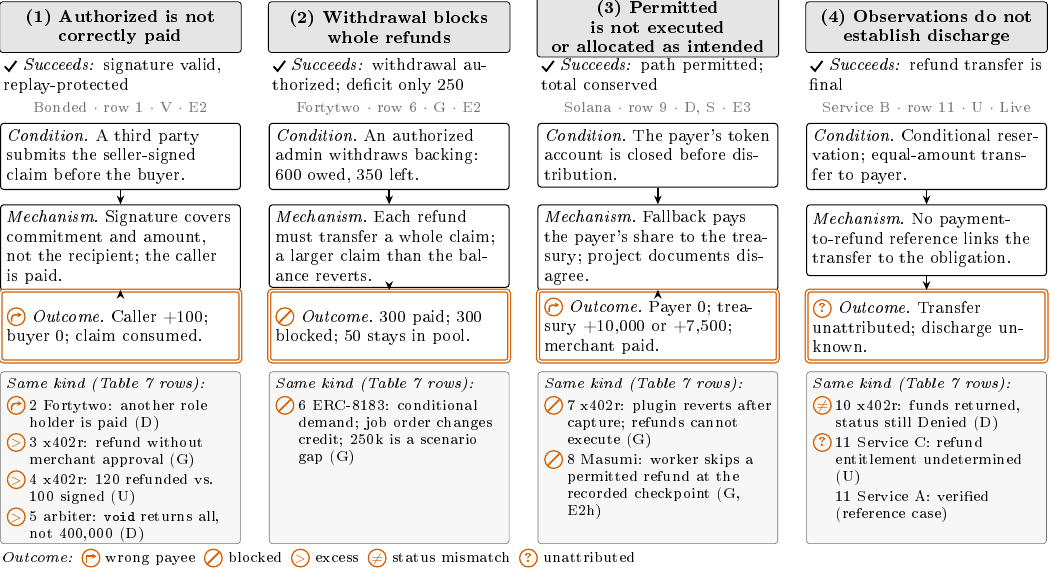}
\caption{Four non-equivalences between payment-level checks and recovery. Each column shows the check that succeeds, one representative case as condition $\rightarrow$ mechanism $\rightarrow$ observed outcome, and the other findings of the same kind. Row numbers, classes (V violation, G missing guarantee, D documented behavior, S inconsistent specification, U undeterminable), and evidence levels refer to Table~\ref{tab:summary}. Columns are parallel, not a sequence.}
\label{fig:overview}
\end{figure*}

\textbf{Finding classes.} We judge each adverse outcome against what the system itself states in contract comments, README, specifications, published refund policies, or recorded service decisions (Table~\ref{tab:guarantees}), and assign one of five classes. \textbf{V} (violation): the outcome violates a stated recovery guarantee. \textbf{G} (missing guarantee): no source promises, and no mechanism enforces, a recovery property beneficiaries plausibly rely on. \textbf{D} (documented behavior): a source documents the behavior as intended for the affected funds, and the outcome is adverse; such documentation makes a finding D rather than V or G. \textbf{S} (inconsistent specification): the system's own sources disagree on the rule. \textbf{U} (undeterminable): the available rule or evidence does not decide the outcome. A finding whose sources conflict can carry two classes (row~9 of Table~\ref{tab:summary} is D and S). Fig.~\ref{fig:overview} groups the main findings into four \emph{non-equivalences}, each pairing a payment-level check that succeeds with a recovery property it does not establish.

\textbf{Assessment procedure.} We apply a six-step procedure to each case. \textbf{(1)~Rule and trust boundary}: fix the governing specification, agreement, or service decision and its version, and record who may invoke, approve, receive, or withdraw. \textbf{(2)~Qualification}: record beneficiary, asset, amount, and trigger; mark the obligation \emph{established}, \emph{conditional}, \emph{disputed}, \emph{unknown}, or \emph{not applicable}. \textbf{(3)~Checkpoint}: fix network, token, integer unit, funding pool, and order states; aggregate established liabilities separately from conditional demand. \textbf{(4)~Paths}: for each path, record actions, required actors, balances and allowances, deadlines, account state, and fault assumptions. \textbf{(5)~Credit}: match obligation and payment to the payout's recipient, asset, amount, and finality; credit covering several obligations requires allocation metadata. \textbf{(6)~Judgments}: report actual recovery (full, partial, none, unknown), executable recovery (supported under conditions, blocked for a named path, unresolved), and verified recovery (supported, supported non-discharge, unknown). Table~\ref{tab:worked} applies the procedure to four representative cases; Appendix~\ref{app:evidence} indexes the corresponding case evidence.

\begin{table*}[t]
\caption{Worked applications of the assessment procedure (\S\ref{sec:model}).}
\label{tab:worked}
\centering\scriptsize
\setlength{\tabcolsep}{3pt}
\begin{tabularx}{\textwidth}{@{}l>{\hsize=1.2\hsize}X>{\hsize=1.7\hsize}X>{\hsize=1.2\hsize}X>{\hsize=0.6\hsize}X>{\hsize=0.7\hsize}X>{\hsize=0.6\hsize}Xc@{}}
\toprule
Case & Obligation (steps 1--3) & Adverse scenario (steps 4--5) & Control & Actual & Executable & Verified & Class\\
\midrule
BondedEscrow & Buyer owed 100 test-USDC & Third party submits first $\rightarrow$ submitter $+100$, buyer 0, claim consumed & Buyer or bound relay submits $\rightarrow$ buyer $+100$ & None & Blocked once consumed & Non-discharge supported & V\\
Fortytwo & Buyers owed 600 test-USDC& Admin withdraws to 350 $\rightarrow$ two refunds paid; third (300) reverts, 50 left & $+250$ top-up $\rightarrow$ third refund paid & Partial & After $+250$ & Supported & G\\
Solana & Payer's unspent share & Payer's ATA closed before distribution $\rightarrow$ share sent to treasury & ATA recreated first $\rightarrow$ payer paid & None & Only if ATA recreated & Treasury receipt; discharge unresolved & D, S\\
\midrule
Service B & Conditional reservation & Fee settles $\rightarrow$ equal-amount transfer arrives, no authenticated link & -- & Unknown & Not assessed & Unknown & U\\
Service C & Paid request& Payment settles $\rightarrow$ HTTP 502 $\rightarrow$ no return within one hour & -- & -- & -- & -- & U\\
\bottomrule
\end{tabularx}
\end{table*}

\section{Study Design}\label{sec:design}
\textbf{Selection.}
We use purposive selection to examine recovery-related behavior through inspectable source code and execution records.The retained registry contains 28 paths in 19 canonical groups(Appendix~\ref{app:discovery}).Table~\ref{tab:systems} lists eight x402 implementations and two
related contract systems: ERC-8183 job escrow~\cite{erc8183,erc8183code}and the 1inch limit-order protocol~\cite{oneinch}.

\begin{table}[t]
\caption{Systems studied. Run counts, controls, and evidence levels are in Table~\ref{tab:coverage}; versions are in Appendix~\ref{app:systems}.}
\label{tab:systems}
\centering\scriptsize
\setlength{\tabcolsep}{3pt}
\begin{tabularx}{\columnwidth}{@{}lXX@{}}
\toprule
System & Recovery funded by & Paths examined\\
\midrule
BondedEscrow (PoC)~\cite{bonded} & Seller bond pool & Signed refund claim\\
Fortytwo X402Escrow~\cite{fortytwo} & Retained buyer principal & Timeout refund, release, withdrawal\\
x402r contracts, SDK~\cite{x402r,x402rsdk,arbiter} & Retained escrow; merchant allowance & Void, refund, disputes, plugins\\
Auth-Capture~\cite{commerce} & Retained (pre-capture); operator liquidity (post-capture) & Reclaim, refund\\
x402 EVM Batch~\cite{x402spec} & Retained channel deposit & Refund, voucher settlement\\
Solana payment channels~\cite{solchan,solbatch} & Escrowed deposit & Residual return, distribution\\
Masumi~\cite{masumi} & Cardano escrow UTxO & Worker refund, buyer withdrawal\\
Cardano facilitator~\cite{cardano} & Direct or script escrow & Settlement, release\\
ERC-8183 (related)~\cite{erc8183code} & Shared job pool & Rejection, expiry, claims\\
1inch LOP (related)~\cite{oneinch} & Order clone balance & Cancellation, rescue\\
\midrule
Three live services & Merchant liquidity & Service-linked refunds\\
\bottomrule
\end{tabularx}
\end{table}

\textbf{Execution and controls.}
We pin each implementation to a source revision (Appendix~\ref{app:systems}) and, where the archived case identifies a comparable condition, pair adverse executions with controls. Each control changes one condition, named in Table~\ref{tab:coverage}: the submitting party, the recipient binding, the withdrawal amount, recapitalization, execution order, account state, or the failure point. Each intervention (Table~\ref{tab:interventions}) runs as a further control on the same fixture. Tests run the project contracts at the pinned revision. Appendices~\ref{app:evidence} and~\ref{app:scenarios} map each finding
to its scenario, controls, case identifiers, source revision, and outputs; the raw archives needed for independent replay are not publicly released (Appendix~\ref{app:systems}).

EVM tests use local Foundry or Anvil chains with mock tokens of six or eighteen decimals; selected x402r tests use forks with local arbitration substitutes. Solana tests run, on a local validator with test mints, a verifiably rebuilt program byte-identical to the mainnet deployment; the mainnet program itself is only read. Masumi evidence consists of historical Cardano Preprod transactions, rechecked through a public chain indexer. At each accounting checkpoint, we record the obligation, actors and actions, available funds, execution state, and recipient credit in integer token units, reconciling the available balance records. We follow each fixture's convention: ``test-USDC'' and ``tokens'' denote whole units of a mock token, and ``units'' or ``atomic units'' its smallest unit. A passing adverse test confirms the asserted adverse outcome; whether it violates a guarantee depends on the applicable rule and finding classification (\S\ref{sec:model}).

\textbf{Evidence levels.} We grade each finding by the strongest evidence we hold: \textbf{E1}~a vulnerable source path; \textbf{E2}~reachable in a controlled environment (local chain or fork), with \textbf{E2h} for historical public-testnet records that are not matched experiments; \textbf{E3}~present in deployed code (byte or program match); \textbf{E4}~deployed configuration verified; \textbf{E5}~observed real-world consequence. Live-service outcomes are marked \emph{Live}.

\begin{table}[t]
\caption{Selected execution coverage. Counts are archived case executions, not independent systems. ``--'' denotes a comparison not established from the retained index; report-level observations are not recoded as matched runs.}
\label{tab:coverage}
\centering\scriptsize
\setlength{\tabcolsep}{2.5pt}
\begin{tabularx}{\columnwidth}{@{}lccX@{}}
\toprule
Case & Adv. & Ctrl. & Contrast or evidence boundary\\
\midrule
BondedEscrow & 1 & 3 & Submitter and recipient-binding controls\\
Fortytwo backing & 1 & 3 & No withdrawal, surplus-only, top-up\\
Fortytwo role payout & 1 & -- & Documented shared-role policy; no matched count\\
ERC-8183 funding & 2 & 4 & Forward/reverse orders; two no-withdrawal, surplus, top-up\\
ERC-8183 roles & 5 cases & -- & Separate role/state cases; conditional qualification\\
x402r F-01/F-02/F-07 & -- & -- & Three selected findings; F-02 over-limit control, unmatched counts\\
x402r plugin & 3 & 1 & Capture-stage boundary; replacement ineffective\\
x402r pending/freeze & -- & -- & Timing/configuration records; no matched count\\
x402r Denied & 1 & -- & Return/status observation; no matched control\\
Auth-Capture & 1 & 2 & Funding sources and configuration differ\\
EVM Batch nonce & 1 & 1 & Opposite execution order; re-signing\\
Solana channels & 2 & 4 & Account-state controls\\
Masumi (E2h) & -- & -- & Historical, unmatched Preprod records\\
Cardano facilitator & -- & -- & Limited settlement/release observations\\
\bottomrule
\end{tabularx}
\end{table}

\textbf{Live verification.} For live services we pay from a research-controlled wallet, establish entitlement from the service's stated refund rule or a recorded service decision, and then try to link obligation, original payment, recovery transaction, and beneficiary credit using receipts, Transfer events, balances, and finality observations. A payout counts as verified only if a service-provided reference links it to the obligation. Paid mainnet interactions followed a written plan fixing the request, the maximum payment, and a no-retry rule; the testnet interaction followed a pilot plan. We monitored the payer's address afterward (for one hour in the mainnet cases), checking candidate transfers against finalized blocks. We separate the time at which finality was observed from the time a transfer became final, because periodic observation bounds only the latter.

\textbf{Ecosystem census.} We drew x402 resources from two archived discovery feeds, including x402scan~\cite{x402scan}, frozen on October~15, 2026. Of 640 discovered resources, 248 were removed by recorded static exclusion rules, and three of the remaining 392 were excluded as potentially state-changing, leaving 389. We issued one unauthenticated, unpaid GET request per resource and counted a response as a payment challenge only if it returned HTTP~402 with a parseable, nonempty list of payment options. The 36 host-proxy snapshots are exactly the 36 distinct \texttt{host\_proxy} values among those 389 eligible GET rows. Their checked paths were coded for explicit refund, no charge for failed requests, duplicate-charge prevention, no relevant policy observed, or undeterminable.

\textbf{Ethical considerations.}
Experiments involving withdrawals, recipient binding, plugin failures, and account states used controlled local deployments, forks, or local validators with test assets. Production interactions used publicly accessible purchase interfaces and payment workflows. 

\textbf{Disclosure and confidentiality.} When we identified security issues affecting live service providers, we followed the principles of responsible vulnerability disclosure. We privately reported our findings to the relevant parties and provided sufficient technical detail to reproduce and verify each issue. For issues that remain unpatched, we will withhold any details that could enable attacks, including target-specific payloads or reproduction steps that could facilitate abuse. As remediation progresses, we will continue to communicate and collaborate with the remaining vendors.

\textbf{Generative AI use.}
Codex assisted source inspection, evidence organization, validation-code development, manuscript revision, and language editing. Claude Code assisted manuscript revision and language editing. ChatGPT provided suggestions and supported information gathering.Generative AI was used for editorial purposes in this manuscript, and all outputs were inspected by the authors to ensure accuracy and originality

\section{Authorization and Beneficiary Binding}\label{sec:binding}
Recovery transactions are often submitted by someone other than the beneficiary: a merchant authorizes, a relayer submits, a buyer is owed. Three checks are therefore distinct: who may act, whether the action is approved for \emph{this} obligation and amount, and who receives the funds. Refund-recipient authentication is a known payment-protocol concern~\cite{mccorry}; typed signatures bind a recipient only if it is signed and enforced~\cite{eip712}.

\textbf{Valid authorization, wrong payee (BondedEscrow, V).} In BondedEscrow~\cite{bonded}, a seller-signed claim refunds 100 test-USDC to the buyer. When the buyer submits it, the buyer is paid. When a third party (A1) submits the same signature first, the contract pays the submitter in full, credits the buyer zero, and marks the commitment settled, so the buyer's later claim reverts. The signature binds the commitment and amount but not the recipient; the payout follows \texttt{msg.sender} (Listing~\ref{lst:bonded}). Replay protection works as intended, and that is exactly what locks the rightful buyer out. Binding the buyer as recipient in the signed claim is a preventive repair that keeps delegated submission (Table~\ref{tab:interventions}): in our control, a relayer's submission credits the buyer the full 100 test-USDC, as does direct submission by the buyer. The repair does not return a refund already paid to a third party. The repository is a public refund prototype.

\emph{Feasibility and impact.} The attacker needs only the seller's signature. Any holder of the signed claim can submit it; the local tests show that the first successful caller receives the payout and consumes the claim. For the affected claim the buyer receives nothing and cannot resubmit; only compensation outside the contract can make the buyer whole.

\begin{tcolorbox}[
  float=t,
  colback=CodeBackground,
  colframe=CodeBorder,
  boxrule=0.45pt,
  arc=1.5mm,
  boxsep=0pt,
  left=17pt,
  right=5pt,
  top=6pt,
  bottom=6pt
]
\begin{lstlisting}[
  style=bondedpaper,
  caption={BondedEscrow claim excerpt.
  The signature binds the commitment and amount,
  but the payout goes to the caller.
  Gray comments are ours; line numbers refer to this excerpt.},
  label={lst:bonded}
]
if (commitmentSettled[requestCommitment])
    revert AlreadySettled();
...
bytes32 structHash = keccak256(abi.encode(
    REFUND_CLAIM_TYPEHASH, requestCommitment, amount));
    (*\ours{// signed: commitment, amount}*)
...
address recovered = ECDSA.recover(digest, signature);
require(recovered == sellerAddress, InvalidSignature());
...
commitmentSettled[requestCommitment] = true;
// Recipient is not bound by the signed claim
(*@\textcolor{CodeEmphasis}{\bfseries token.safeTransfer(msg.sender, amount);}@*)
// paid to: msg.sender (not signed)
\end{lstlisting}
\end{tcolorbox}

\textbf{Valid role, wrong facilitator (Fortytwo, D).} Fortytwo~\cite{fortytwo}
pays an escrow's facilitator share to whichever \texttt{FACILITATOR\_ROLE} holder calls release, without recording which facilitator created the escrow. In the archived test, a second role holder (A2) released an escrow created by the first and received that share, which the creating facilitator was owed. The README documents payout to any role-holding caller, so per-escrow isolation holds only if the role is never shared among independent parties.

\textbf{Correct recipient, missing approval (x402r, G).} In x402r~\cite{x402r}, when the operator's refund precondition is absent or permissive, \texttt{PaymentOperator.refund()} accepts a non-merchant caller. For a captured payment within its refund window, and with a sufficient merchant allowance to the refund collector, that caller can move merchant funds back to the original payer. The recipient stays bound to the payer and the escrow still caps the refundable amount, but the merchant never approves the individual refund. The refund entry point has no caller-role check, so the payer could invoke it under the same permissive and allowance conditions.

\textbf{Ambiguous approval scope (x402r, U).} x402r's \texttt{SignatureCondition} compares each refund amount with a signed limit without decrementing that limit. With 1,000 tokens refundable and an approval of 100, two refunds of 60 both succeed: the payer receives 120, the remaining refundable balance falls to 880, and the stored approval and nonce remain at 100 and~1. A separate call for 100 tokens plus one atomic unit is rejected, so the limit is enforced per call. Nothing in the contract states whether the approval is a per-call limit or a cumulative budget; under the cumulative reading, the two refunds exceed it by 20\%, though not the original refundable amount. The x402 EVM Batch contract shows cumulative accounting: replaying a voucher pays nothing more, an increased voucher pays only the increment, and modified batch claims and reused refund nonces are rejected. Repeated refunds add nothing when each authorization is consumed against stored state; when it is only compared with a ceiling, they can exceed a cumulative approval.

\textbf{Recorded amount, full-balance void (x402r, D).}In a Kleros-style arbitration example~\cite{arbiter}, a payment authorizes 1,000,000 units and the dispute request records 400,000. When the payer wins, the bridge invokes \texttt{void}, which takes no amount and returns the entire 1,000,000-unit uncaptured balance, so the recorded amount does not limit what this path returns. The payer receives no more than it originally authorized, but the 600,000 units outside the dispute which remained uncaptured before the void, are returned as well. The example bridge itself executes the decision through \texttt{void}, and no source states a partial-return rule, so we classify the outcome as D. An integration that limits recovery to the adjudicated amount would need an amount-bearing operation.

\textbf{Answer to RQ1: authorization alone does not ensure correct payout.} Signature validity and replay protection do not by themselves establish that a payout reaches the entitled beneficiary, has the required obligation-specific approval, or conforms to the applicable amount rule. These properties require separate checks against the governing rule and the execution path.

\section{Funding and Reserve Protection}\label{sec:backing}
Recovery requires sufficient funds at execution time. A holding contract can return retained principal, whereas post-disbursement refunds draw on separately available funds, such as a merchant's balance. When several claims share a pool that an A2 administrator can withdraw from, initial funding does not guarantee that sufficient backing remains for subsequent recover.

\textbf{Blocked refunds exceed the funding deficit (Fortytwo, G).} At the checkpoint, three buyers in a Fortytwo pool are owed timeout refunds totaling 600 test-USDC; with full backing, all three succeed. After the administrator withdraws active principal, 350 remain. In the tested order, the first two refunds pay 300 in total and the remaining 300-test-USDC refund reverts, leaving 50 in the pool. A deficit of 250 thus blocks a whole refund of 300, because the residual cannot partially satisfy that claim, and that buyer receives nothing (Table~\ref{tab:funding}). Restricting withdrawals to surplus preserves all three refunds (preventive), and a 250-test-USDC top-up after the failure lets the blocked refund complete (restorative; Table~\ref{tab:interventions}). The tested \texttt{rescueTokens} path enforces no reserve for outstanding refunds. Its source comment describes a temporary rescue of unowned tokens and asks the administrator to verify ownership, but nothing enforces this on-chain, and no source documents withdrawing active principal as intended, so we classify the finding as G. ERC-8183, whose rejection demand is conditional, is discussed below.

\emph{Impact.} In the tested Fortytwo sequence, the blocked 300-unit claim and 50-unit residual differ by the 250-unit deficit. The residual bound in \S\ref{sec:model} applies when every claim is attempted and insufficient balance is the only failure cause. ERC-8183's two tested orders change which jobs receive immediate credit. Buyers who are \emph{not} paid are blocked from more, in total, than the pool is short, and a 250-unit top-up, not a 300-unit one, suffices to restore everyone; an operator who measures solvency with $D_a$ alone sees a smaller problem than its buyers experience. These fixed executions show order-dependent credit.

\textbf{Execution order changes job-level recovery (ERC-8183, G).}
Eight Funded jobs retain 775,000 atomic units that evaluator rejections
would return to the client; at the checkpoint this is conditional
rejection demand, not an established liability
(Appendix~\ref{app:supp}). An authorized withdrawal of 250,000 leaves
525,000, and each rejection transfers the job's entire remaining budget
or reverts without completing the rejection. Forward job-ID order
returns 475,000 and leaves 300,000 unexecuted, with a residual of
50,000; reverse order returns 500,000 and leaves 275,000 unexecuted,
with a residual of 25,000. The scenario funding gap $G_s$ is 250,000 in
both orders, so order changes which jobs receive credit and how much
residual remains, not $G_s$. Without withdrawal, or with withdrawals
restricted to surplus, all tested rejections succeed, and a
250,000-unit top-up completes the unexecuted ones. The whole-transfer
constraint is the same as in Fortytwo, but the obligation status
differs: Fortytwo's refunds were already payable, whereas these were
conditional.

\begin{table}[t]
\caption{Whole-claim refunds after an authorized withdrawal. Fortytwo in test-USDC; ERC-8183 in thousands of atomic units.}
\label{tab:funding}
\centering\scriptsize
\setlength{\tabcolsep}{1pt}
\begin{tabular}{@{}lrrrrrr@{}}
\toprule
System / order & Demand & Avail. & Credited & Blocked & Residual & Deficit / gap\\
\midrule
Fortytwo & 600 & 350 & 300 & 300 & 50 & 250\\
ERC-8183, forward$^\dagger$ & 775 & 525 & 475 & 300 & 50 & 250\\
ERC-8183, reverse$^\dagger$ & 775 & 525 & 500 & 275 & 25 & 250\\
\midrule
\multicolumn{7}{@{}p{0.97\columnwidth}@{}}{Controls: no/surplus-only withdrawal; top-up of 250 test-USDC (Fortytwo) or 250,000 atomic MockUSDC units (ERC).}\\
\multicolumn{7}{@{}p{0.97\columnwidth}@{}}{$^\dagger$Conditional demand: ``Blocked'' means unexecuted, and the last column is the scenario funding gap $G_s$, not an established liability.}\\
\bottomrule
\end{tabular}
\end{table}

\textbf{The funding source changes at capture (Auth-Capture, D).} In the commerce-payments auth-capture contracts~\cite{commerce} (three local runs, 100 atomic units each), the payer reclaims principal retained in the operator's token store after authorization expiry. After capture, a refund needs operator-controlled liquidity: with that liquidity depleted the refund reverts, adding external principal restores it, and a repeated refund is then rejected. The failed refund still consumed 50,231 gas, compared with 72,708 for the completed one, so unsuccessful recovery attempts carry cost without credit. The two paths also differ in configuration, so we attribute the difference to the funding source as documented rather than to capture alone. Archived fork tests of the same contracts show the same split: an authorization of 60~USDC is captured at 25~USDC, 10~USDC is refunded from operator-provided funds, and the uncaptured remainder returns through void or expiry reclaim (Appendix~\ref{app:supp}). For buyers, the same refund operation draws on contract-held funds before capture and on operator liquidity after it.

\textbf{Fees can consume small claims.} A beneficiary who pays the execution fee recovers the claim minus that fee. At 2,000~USDC per ETH, a 50,000-gas refund (the completed Auth-Capture refund used 72,708) costs 100 atomic USDC units at 0.001~gwei and 1,000 units at 0.01~gwei, the whole of a 1,000-unit (0.001~USDC) claim (fee grid in Appendix~\ref{app:supp}).

\textbf{Answer to RQ2: withdrawals can block whole refunds.} Under the one-pass conditions in \S\ref{sec:model}, the unexecuted amount equals the funding deficit plus the residual balance. When a withdrawal leaves the pool underfunded and the residual is positive, the amount awaiting recovery exceeds the top-up needed to complete the remaining whole refunds. For ERC-8183, where demand is conditional, execution order changes which jobs receive credit and the residual, but not the scenario gap $G_s$.

\section{Execution and Path Preservation}\label{sec:exec}
Contract permission is necessary but not sufficient for recovery. Under benign faults (A3), a permitted path can be bound to a component that later fails, driven by an off-chain process whose state diverges from the chain, left unprotected by a configuration that does not hold disputed funds, stalled by participants who do not act, or made to deliver funds to a party other than the one the rule intends. We present the cases in that order; Table~\ref{tab:interventions} classifies every intervention we tested.

\begin{table*}[t]
\caption{Interventions tested, by category. \emph{Preventive}: stops the adverse outcome before it occurs. \emph{Restorative}: makes a blocked obligation executable again. \emph{Compensating}: a new transfer after funds went to the wrong party. \emph{Diagnostic}: makes the outcome verifiable without moving funds.}
\label{tab:interventions}
\centering\scriptsize
\setlength{\tabcolsep}{3pt}
\begin{tabularx}{\textwidth}{@{}>{\hsize=1.15\hsize}Xl>{\hsize=0.7\hsize}X>{\hsize=1.05\hsize}X>{\hsize=1.1\hsize}X@{}}
\toprule
Intervention & System & Category & Effective when & Not effective when\\
\midrule
Bind the buyer as recipient in the signed claim & BondedEscrow & Preventive (code) & Before any claim is submitted & A refund was already paid to a third party\\
Restrict admin withdrawal to surplus & Fortytwo, ERC-8183 & Preventive (code or policy) & Before withdrawal & --\\
Top up 250 test-USDC & Fortytwo & Restorative & After a timeout refund is blocked & No outside party funds it\\
Top up 250,000 atomic MockUSDC units & ERC-8183 & Restorative & After the tested rejection sequence blocks & No outside party funds it\\
Add external principal to operator liquidity & Auth-Capture & Restorative & After the post-capture refund reverts & --\\
Deploy a healthy operator & x402r & Attempted restorative; ineffective & -- & Captured payments stay bound to the old operator\\
Fail at capture instead of at refund (control) & x402r & Boundary control & Before capture: rollback, then expiry reclaim & After capture\\
Freeze the request & x402r & Preventive & Before capture & After capture (does not reverse it)\\
Rejection, claim withdrawal, or expiry & ERC-8183 & Qualification/path activation & The job state permits the action & No party acts\\
Re-sign the refund at the new nonce & EVM Batch & Restorative & After a direct refund invalidates the signature & --\\
Null-handling fix in the worker predicate & Masumi & Restorative (off-chain code; E2h) & The UTxO remains refund-authorized & --\\
Buyer-signed \texttt{WithdrawRefund} via the contract & Masumi & Alternative path (bypasses worker) & The buyer can sign & Beneficiary unavailable\\
Recreate the payer ATA before distribution & Solana channels & Preventive & Before distribution & After distribution; returning funds would need a compensating transfer (untested)\\
Reconcile request status with asset movement & x402r & Diagnostic & Any time & --\\
Merchant payment-to-refund reference & Live services & Diagnostic & The merchant provides it & Absent at Service B\\
\bottomrule
\end{tabularx}
\end{table*}

\grp{(a) Execution failures: a permitted refund does not run.}

\textbf{Refunds bound to a failing plugin (x402r, G).} An x402r operator stores an immutable refund precondition and checks it before invoking the escrow refund (Listing~\ref{lst:x402r}). For three captured payments under an operator whose refund condition reverts, all tested refund calls fail and the refundable amounts remain unchanged. Deploying a healthy operator does not restore these refunds, because the payments remain bound to the original operator, and expiry-based reclaim fails because no uncaptured principal remains. In the control, the capture hook reverts instead: the transaction rolls back, and after expiry the payer reclaims the retained principal. In the tested configuration, capture is thus the boundary after which a component failure can strand a refund.

\begin{tcolorbox}[
  float=t,
  colback=CodeBackground,
  colframe=CodeBorder,
  boxrule=0.45pt,
  arc=1.5mm,
  boxsep=0pt,
  left=17pt,
  right=5pt,
  top=6pt,
  bottom=6pt
]
\begin{lstlisting}[
  style=bondedpaper,
  caption={x402r refund excerpts.
  The immutable condition is checked before the escrow refund.
  A reverting check prevents that call.
  Ellipses mark omissions; gray comments are ours.
  Line numbers refer to this excerpt.},
  label={lst:x402r}
]
// Fixed when the operator is deployed
(*@\textcolor{CodeEmphasis}{\bfseries ICondition public immutable}@*)
    (*@\textcolor{CodeEmphasis}{\bfseries REFUND\_PRE\_ACTION\_CONDITION;}@*)
...
// Checked before the escrow refund
if (address(REFUND_PRE_ACTION_CONDITION)
    != address(0)) {
  if (!REFUND_PRE_ACTION_CONDITION.check(
      paymentInfo, amount,
      msg.sender, collectorData))
    revert PreActionConditionNotMet();
}
ESCROW.refund(paymentInfo, amount,
    tokenCollector, collectorData);
\end{lstlisting}
\end{tcolorbox}

\textbf{Worker state skips a permitted refund (Masumi, G).} Archived Cardano Preprod records~\cite{masumi} show a refund-authorized UTxO with an empty on-chain \texttt{resultHash}, while the worker's database retained a nonempty value. Because the worker query requires \texttt{resultHash: null}, it excluded the corresponding purchase at the recorded checkpoint, although the contract permitted the refund. Contract inspection alone would not reveal this mismatch. In the archived repair run, correcting the null handling let the worker select the purchase, and a payout of 4,986,670 lovelace was confirmed; for a separate obligation, a buyer-signed \texttt{WithdrawRefund} through the original contract returned the same amount. Automatic recovery thus depended on off-chain state while the contract path stayed open. No versioned source promises that the worker processes every eligible refund, and nothing enforces it, so we classify the finding as G.

\textbf{Pending does not imply frozen (x402r).} A buyer who has filed a refund request may expect the disputed funds to be held. In the tested configuration without a capture precondition, the receiver captured a payment while its refund request remained \texttt{Pending}, and a subsequent \texttt{void} reverted because no uncaptured balance remained. Separately, a request remained \texttt{Pending} after its refund expiry passed without arbiter action, and an outsider's resolution attempt failed. A configured freeze applied before capture blocked it, whereas one applied afterward did not reverse the completed capture. \texttt{Pending} alone thus neither prevented capture nor ensured resolution at expiry; fund preservation depended on the configured enforcement and when it took effect.

\textbf{Progress depends on roles and shared state.} Five ERC-8183 cases examine a job funded with 100,000 atomic units. At the recorded checkpoint, a provider's pending claim leaves the client's refund entitlement unresolved. In the respective tested states, a valid client rejection, an evaluator rejection, or withdrawal of the provider's claim enables a full return to the client. After expiry with no pending claim, an outsider can also execute the refund. The client's own rejection requires a permitted job state; other tested paths depend on evaluator or provider action, or expiry. In the x402 EVM Batch contract, direct and signed refunds share a nonce: a direct refund of 400 tokens advances it, invalidating a 600-token refund signature issued at the previous nonce. Executing the signed refund first lets both refunds complete without re-signing; in the direct-first order, re-signing at the updated nonce enables the remaining refund. Both completed sequences return 1,000 tokens, and reuse of the stale signature is rejected. An intervening state change can thus make a previously valid authorization unusable, requiring coordination or renewed signing.

\grp{(b) Allocation failures: a refund runs but pays the wrong party.}

\textbf{Account state redirects the payer's share (Solana, D, S).} Local executions examine the residual-return and batch-settlement paths~\cite{solchan} with healthy, closed, and recreated payer associated token accounts (ATAs). With a healthy ATA, residual return credits the payer with 10,000 units; batch settlement credits the payer with 7,500 and the merchant with 2,500. With the payer's ATA closed, the corresponding payer share goes to the treasury, while the batch-settlement merchant still receives 2,500. Recreating the ATA before distribution enables payment to the payer in the tested controls; it does not recover funds already redirected. The program instruction documentation specifies redirection and forfeiture, whereas the state-machine description specifies a hard failure. The tested implementation follows the redirection rule, but the retained records do not establish which specification takes precedence. We therefore report documented fallback behavior (D) and inconsistent specifications (S).

\textbf{Answer to RQ3: permitted is not executed or allocated as intended.} Paths failed at component boundaries: an immutable binding after capture, a mismatch between the worker's database and on-chain data, and a closed account at distribution. The coordination cases add a dependence on participants: a permitted refund can wait on another role or be invalidated by a shared nonce. Interventions at the same boundaries prevented or restored several failures (Table~\ref{tab:interventions}), but none restored the x402r plugin refunds.

\section{Verification and Attribution}\label{sec:verify}
Verified recovery requires evidence that links a payout to its obligation (\S\ref{sec:model}). We first show that contract status and API responses can misreport fund movement, and then examine live services and published refund commitments.

\grp{(a) Contract and API state: the reported outcome differs from the fund movement.}

\textbf{Request status does not establish fund movement (x402r, D).} In the tested execution, an authorized \texttt{void} returned the full uncaptured balance before the request hook ran. The request was already marked \texttt{Denied}, so the hook's guard left its status and zero approved amount unchanged. The payer therefore received the funds while the request remained \texttt{Denied}, and the SDK~\cite{x402rsdk} accurately reported that state. Treating \texttt{Denied} as evidence of no payout would misclassify this execution. Reconciling request status with asset movement is diagnostic: it identifies the completed return without initiating another transfer (Table~\ref{tab:interventions}).

\textbf{API success does not establish payer credit (Solana).} In an HTTP-facilitator integration of the Solana payment-channel program (\S\ref{sec:exec}), with local adaptations for mint advertisement and treasury configuration, a channel funded with 10,000 units accrued a merchant charge of 2,000. With the payer's token account closed (the condition of row~9 in Table~\ref{tab:summary}), the refund endpoint reported success for 8,000 units, while balance changes showed zero credit to the payer, 2,000 units to the merchant, and 8,000 to the treasury. An agent that trusted the response would conclude it had been refunded; only the redirect event and balance records established the actual allocation.

\grp{(b) Live services and published commitments.}

\textbf{Live recovery.} We examined four recovery interactions at three live x402 services (Table~\ref{tab:live}). Service~A had an explicit full-refund promise and discharged two obligations, one on a testnet and one on a mainnet. For each, the merchant's response linked the payment to the refund transaction, and receipts, Transfer events, balances, and finality observations confirmed full credit to the original payer. This is a positive control under cooperative conditions with available liquidity. Service~B recorded a merchant-approved conditional reservation for the original payer, payable after a required fee settled. The archive retains the fee payment and a finalized candidate wallet transfer matching the reserved asset and amount, but no authenticated reference links that transfer to the approved request; whether this obligation was discharged is unknown. Service~C settled a payment and then returned HTTP~502; its terms and the case record do not establish whether that outcome entitles the buyer to a refund, and no matching return appeared within a one-hour window. Neither the transfer at B nor the error at C settles whether an obligation was fulfilled: B lacks attribution, and C lacks an established entitlement.

The cases fail verification for different reasons, and the difference matters to whoever must act. At Service~B, money moved, but a buyer with several open requests cannot tell which one, if any, the transfer settles. Earlier interactions with the same service illustrate this ambiguity:refund approvals sharing the same placeholder reason and amount were followed by equal-amount inflows without authenticated order references. A merchant reconciling its books, or a buyer disputing a missing refund, has no record from which to decide whether a later transfer pays a particular claim or duplicates one. At Service~C, the problem precedes payment: the service's terms do not say whether a paid request that ends in a gateway error is refundable, so there is no obligation against which absent payment could be measured. Our strict definition counts both as unknown, not as zero; matching B only by amount and time leaves order attribution unverified, while C still needs an applicable eligibility rule.

\begin{table}[t]
\caption{Live recovery interactions. Exact amounts and transaction identifiers remain in restricted evidence. Row C is not an established obligation and is not a recovery outcome.}
\label{tab:live}
\centering\scriptsize
\setlength{\tabcolsep}{2.5pt}
\begin{tabularx}{\columnwidth}{@{}lp{1.45cm}XX@{}}
\toprule
Case & Obligation status & Payment-to-payout link & Verified credit\\
\midrule
A / testnet & Established refund & Merchant reference, Transfer, finality & Full\\
A / mainnet & Established refund & Same & Full\\
B / mainnet & Conditional reservation; eligibility disputed & Finalized equal-amount transfer; no authenticated link & Unknown\\
\midrule
C / mainnet & Not established: paid request, then HTTP 502 & -- & Not assessable\\
\bottomrule
\end{tabularx}
\end{table}

\begin{figure}[t]
\centering
\includegraphics{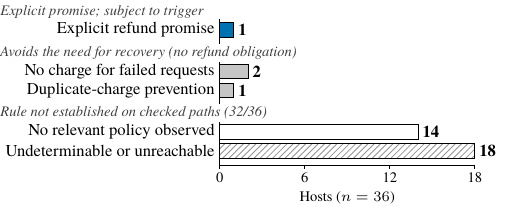}
\caption{Recovery-commitment categories observed across 36 x402 host-proxy snapshots. A host is a domain, not an authenticated merchant, and the sample is not representative. An applicable refund promise can support an obligation when its condition is met; ``no relevant policy observed'' and ``undeterminable'' do not establish that no policy exists.}
\label{fig:eco}
\end{figure}

\textbf{Ecosystem observability.} Of the 389 observed resources (\S\ref{sec:design}), 287 (73.8\%) returned a parseable HTTP~402 payment challenge. Three hosts account for 59.9\% of these resources and 77.7\% of the valid challenges, so the counts describe resources, not independent merchants; a resource without a valid challenge may still support payment through another path. Recovery commitments are far less visible (Fig.~\ref{fig:eco}). Across the 36 hosts, the checked material contained one explicit refund promise, two commitments not to charge failed requests, and one against duplicate charges; no relevant policy was observed on the checked paths for 14 hosts, and the remaining 18 snapshots were undeterminable or unreachable. These commitments differ in effect: not charging a failed request removes the need for recovery, whereas a refund promise can establish an obligation when its conditions are met. Because core x402 does not specify refund processing, a buyer must assess eligibility against the applicable service rules or decisions.

\textbf{Answer to RQ4: observations alone do not establish discharge.} Request status, API success, and transfer finality do not by themselves establish that a recovery obligation was discharged. Verification requires an authenticated link between the obligation, original payment, and beneficiary credit. Without that link, an observed transfer remains unattributed; without an applicable rule or decision establishing entitlement, a failed paid request cannot be classified as an unpaid refund. Limited policy visibility further complicates eligibility assessment. A structured refund receipt could help preserve the required references~\cite{hopley}, but cannot itself establish entitlement or substitute for evidence of beneficiary credit.

\section{Discussion}\label{sec:discussion}
\begin{table*}[t]
\caption{Recovery failures and hazards found in this study, grouped by non-equivalence and the recovery property at issue; Table~\ref{tab:guarantees} gives each row's guarantee basis. Class: V violates a stated recovery guarantee; G missing guarantee; D documented behavior with an adverse outcome; S inconsistent specification; U undeterminable. Actor: A1 unprivileged, A2 privileged, A3 fault, A4 verifier (\S\ref{sec:model}). Level: highest evidence level established (\S\ref{sec:design}); coverage per case is in Table~\ref{tab:coverage}. Not listed: three coordination observations in \S\ref{sec:exec} (x402r pending requests, ERC-8183 roles, EVM Batch nonces), which we do not classify; the Auth-Capture funding-source case (\S\ref{sec:backing}, D); and the Solana facilitator's success response (\S\ref{sec:verify}), which arises under the condition of row~9.}
\label{tab:summary}
\centering\footnotesize
\setlength{\tabcolsep}{4pt}
\begin{tabularx}{\textwidth}{@{}rlXccc@{}}
\toprule
\# & System & Condition $\rightarrow$ effect & Actor & Class & Level\\
\midrule
\multicolumn{6}{@{}l}{\emph{(1) Authorized is not correctly paid}: beneficiary binding}\\
1 & BondedEscrow & Third party submits signed claim first $\rightarrow$ submitter paid; buyer's claim consumed & A1 & V & E2\\
2 & Fortytwo & Shared facilitator role $\rightarrow$ a second role holder releases another's escrow and is paid & A2 & D & E2\\
3 & x402r & Permissive refund condition $\rightarrow$ non-merchant triggers merchant-funded refund & A1 & G & E2\\
4 & x402r & Repeated calls under one signed amount $\rightarrow$ 120 refunded against 100 approved & A1/A2 & U & E2\\
5 & x402r arbiter example & Partial decision executed via \texttt{void} $\rightarrow$ entire uncaptured amount returned & A2 & D & E2\\
\midrule
\multicolumn{6}{@{}l}{\emph{(2) Withdrawal blocks whole refunds}: reserve protection}\\
6 & Fortytwo; ERC-8183 & Withdrawable backing, whole-claim refunds $\rightarrow$ unexecuted amount exceeds deficit or gap; job order changes immediate credit & A2 & G & E2\\
\midrule
\multicolumn{6}{@{}l}{\emph{(3) Permitted is not executed or allocated as intended}: path preservation}\\
7 & x402r & Refund plugin reverts after capture $\rightarrow$ captured refunds unexecutable; new operator ineffective & A3 & G & E2\\
8 & Masumi & Worker database diverges from on-chain datum $\rightarrow$ authorized refund not selected at recorded checkpoint & A3 & G & E2h\\
9 & Solana channels & Payer token account closed before distribution $\rightarrow$ payer share sent to treasury & A3 & D, S & E3\\
\midrule
\multicolumn{6}{@{}l}{\emph{(4) Observations do not establish discharge}: payment-to-payout attribution}\\
10 & x402r & \texttt{void} after request marked Denied $\rightarrow$ funds returned; status still Denied & A4 & D & E2\\
11 & Live services & B: unattributable transfer; C: entitlement undetermined; A: verified discharge & A4 & U (B/C); verified (A) & Live\\
\bottomrule
\end{tabularx}
\end{table*}

\textbf{Why payment-level checks miss these failures.} Table~\ref{tab:summary} summarizes the findings. Each adverse outcome coexists with a check that succeeds: signature validity and replay protection (row~1), role authorization (row~2), the escrow's refundable cap (rows 3--5), authorized withdrawal (row~6), contract permission for the refund (rows 7--8), conservation of the distributed total (row~9), an authorized \texttt{void} with an accurately reported request status (row~10), and transaction finality (row~11). Signatures, roles, and replay protection constrain who may act and how often; only an explicit recipient binding constrains who receives funds, and only consumed approvals constrain how much. The failures become visible only when a property is stated per obligation (this beneficiary, this amount, from this pool, verifiably), which is the level at which buyers experience recovery.

\textbf{Who must act.} The fixes fall to different parties. Recipient binding, amount semantics, reserve protection, and upgrade paths are contract design decisions for mechanism authors (rows 1 and 3--7); whether a role is shared across independent parties is a deployment decision (row~2). Worker reconciliation and account checks belong to operators and facilitators (rows 8--9). Attribution and published refund rules belong to merchants and to the protocol, which could carry a refund-policy reference and a payment-to-refund identifier in its messages (rows 10--11).

\textbf{Design requirements.}
\begin{itemize}
\item \textbf{D1 Bind payout to the obligation.} Signed recovery claims should include the beneficiary, and contracts should pay that address regardless of who submits. Authority should be scoped to the specific payment, not only to a role. Our BondedEscrow repair shows that this preserves delegated submission.
\item \textbf{D2 Specify amounts and protect backing.} Approvals should state whether they are per-call or cumulative, and the code should consume them accordingly. Operations that execute an adjudicated amount must take that amount as a parameter. Pools that back outstanding refunds should restrict privileged withdrawals to surplus over established liabilities, and systems should test whole-claim execution, not only aggregate solvency.
\item \textbf{D3 Preserve paths for existing obligations.} Upgrades must reach payments already bound to old components, for example through a migration or an escape path to the beneficiary. Off-chain workers should reconcile against on-chain state rather than cached fields. A pending request should not be assumed to freeze funds. These are recommendations whose liveness we have not evaluated.
\item \textbf{D4 Reconcile decisions with fund movements.} Services should record a payment-to-payout reference, the beneficiary, asset, and amount, and keep adjudication status separate from asset movement. Systems should define in advance what happens to funds owed to an unusable recipient account.
\end{itemize}

\textbf{Limitations.} Classifications depend on the versioned sources in Table~\ref{tab:guarantees}; a source that promised or documented a property would move a G row to V or D. Where sources are silent we use G only for an identified recovery property that is not enforced: Fortytwo enforces no reserve, although its rescue comment cautions that withdrawn tokens should be unowned, and no versioned source promises automatic Masumi worker processing. Row~4 remains U until x402r states whether a signed amount is a per-call ceiling or a cumulative budget. Whether the configurations behind rows 2--7 and 10 occur in deployed contracts (E4) is the main open question, and imposed transaction orders show reachable states, not observed exploitation~\cite{perez,v2e}. Live verification covers four interactions at three services; entitlement follows the services' stated rules and decisions rather than legal adjudication, and strict verification may undercount recovery that occurred without a recorded link.

\section{Related Work}\label{sec:related}
\textbf{x402 and agentic payment security.} Wang et al.~\cite{wang402} study payment correctness and execution safety in facilitator-mediated x402 deployments; Li et al.~\cite{li402} analyze authorization, binding, and replay through formal analysis and implementation tests; Ling et al.~\cite{ling402} examine security invariants across the x402 stack, and a population-scale study measures x402 adoption~\cite{ling402m}. These works secure the payment; we study what happens to funds owed after it. Jiang et al.~\cite{jiang} model x402 and other agent payment protocols in Tamarin, including payment--service--compensation correspondence and a batch-settlement example in which withdrawals defeat later voucher claims. That example is the closest prior result to our backing findings, and Jiang et al. also validate selected findings with implementation PoCs and source-aligned traces. Our analysis adds an obligation-level checkpoint ledger: it separates conditional ERC rejection demand from established liability, reports credited, unexecuted, and residual amounts under two execution orders, and leaves an unattributed live-service transfer unassigned instead of counting it as paid or unpaid.

\textbf{Refund and settlement design.} The Agentic Settlement Protocol~\cite{asp} specifies pre- and post-capture refunds funded from reserves and operator liquidity, with a prospective evaluation; our Auth-Capture and backing results test these funding distinctions in implementations. A categorical refund-receipt draft~\cite{hopley} defines payment-to-refund references, which is exactly the evidence our live verification found missing. Payment-channel designs make participation and collateral assumptions explicit~\cite{sprites,perun,pisa}, and fair exchange and atomic swaps guarantee conditional completion~\cite{fairswap,herlihy}; post-commitment refunds are instead compensating transactions~\cite{sagas} that need their own authorization and funds.

\textbf{Payment-logic and contract security.} Logic flaws arising from partial views across merchants, payment services, and clients are a long-standing concern~\cite{caas,lou}, and McCorry et al.\ showed refund-address attacks on Bitcoin's payment protocol~\cite{mccorry}; BondedEscrow shows the same recipient-binding failure in a signed on-chain claim. Contract analyzers detect bugs, locked or leaked funds, and property violations~\cite{oyente,maian,securify,ethbmc}; Perez and Livshits~\cite{perez} and V2E~\cite{v2e} separate reported vulnerabilities from executable and observed exploits; our findings are executable adverse traces, not observed exploitation. VerX~\cite{verx} verifies temporal properties, including refund backing in a crowdsale, and Solvent~\cite{solvent} verifies liquidity properties that closely match executable recovery. These verifiers may be able to express several of our properties once the entitlement rules are fixed. Our study supplies those rules, the adverse states, and evidence from implementation code, a mainnet-identical program, and live services; we have not encoded the properties for these tools.

\section{Conclusion}
Recovery after payment commitment is where x402's payment guarantees stop and application-specific mechanisms begin. Across eight recovery implementations, two related contract systems, and three live services, payment-level checks repeatedly succeeded while recovery failed. A valid, replay-protected refund signature paid its submitter instead of the buyer. An authorized withdrawal left a buyer's whole refund blocked although the pool's deficit was smaller than the claim. Permitted refunds stalled behind an immutable plugin or a worker's database, or were sent to a treasury by a program identical to its mainnet deployment. Request status, API responses, and finalized transfers did not show which obligation, if any, had been discharged. Binding recipients in signed claims, restricting withdrawals to surplus, and recreating accounts before distribution prevented or restored several of these outcomes (Table~\ref{tab:interventions}). Whether the vulnerable configurations occur in other deployed contracts is the key open question, and the obligation-level analysis we propose gives developers and auditors a concrete way to answer it.


\appendices
\section{Supplementary Results}\label{app:supp}
\textbf{ERC-8183 checkpoint.} Before the measured sequence, preliminary operations left ten jobs in the following state: Job~1 Funded with 75k remaining after a 25k settlement; Jobs 4--10 Funded with 100k each; Job~2 Rejected with its 100k already refunded (excluded from all reported amounts); Job~3 Completed. The 775k demand is the remaining budget of the eight Funded jobs, each payable to the client only after a valid rejection or expiry.

\textbf{ERC-8183 role cases.} Five local cases with a 100k job: an unresolved pending claim leaves entitlement undetermined; invalid claim parameters are rejected; after a valid client rejection, an outsider can trigger the refund; evaluator rejection or provider withdrawal of the claim refunds the client 100k; without a pending claim, expiry lets an outsider execute the refund.

\textbf{EVM Batch nonce coordination.} A signature authorizes a refund of 600 tokens at nonce~0. A direct refund of 400 executed first advances the shared nonce, and the signature fails with \texttt{InvalidRefundNonce}; a re-signed refund at nonce~1 completes. In the reverse order both succeed without re-signing. Both orders return 1,000 in total, and reuse of the old signature is rejected.

\textbf{Commerce-payments fork lifecycle.} On a fork, an authorization of 60~USDC was captured at 25~USDC with a nonzero fee, 10~USDC was refunded from operator-provided funds, and the uncaptured remainder was returned through void or expiry reclaim, confirming the two funding sources of \S\ref{sec:backing}.

\textbf{1inch limit orders.} After partial filling and cancellation, native-order clones returned remaining funds to the maker and blocked further fills. A factory-level rescue authority did not by itself reach clone-held assets.

\textbf{Fee sensitivity.} Over 36 scenarios (50k/100k/200k gas; 0.001/0.01/0.1~gwei; claims of 1,000 to 100,000 atomic USDC units; 2,000~USDC/ETH; beneficiary pays the fee), net recovery is positive in 23, zero in 2, and negative in 11.

\section{Systems, Obligation Types, and Versions}\label{app:systems}
\begin{table}[h]
\caption{Recovery-obligation types by mechanism family.}
\label{tab:families}
\centering\scriptsize
\setlength{\tabcolsep}{2pt}
\begin{tabularx}{\columnwidth}{@{}lXX@{}}
\toprule
Family & Obligation (beneficiary) & Funding; prerequisite\\
\midrule
M1 x402 exact & Payment reimbursement (buyer) & Merchant liquidity; entitlement, cooperation\\
M2 Auth-Capture & Uncaptured return (payer) & Retained principal; expiry or release\\
 & Captured compensation (payer) & Operator liquidity, allowance, action\\
M3 EVM Batch & Unspent balance (payer) & Channel deposit; channel state, path\\
 & Earned settlement (merchant) & Retained share; claim, progressing caller\\
M4 Solana channels & Unspent deposit (payer) & Escrow balance; valid recipient account\\
 & Earned settlement (merchant) & Voucher share; account, distribution\\
M5 x402r & Refund or dispute allocation (entitled party) & Escrow or merchant liquidity; policy, role, state\\
M6 Masumi & Escrow refund (buyer) & Escrow UTxO; datum and contract state\\
M7 ERC-8183 & Job escrow return (client) & Shared pool; job state, roles\\
M8 Fortytwo & Timeout return (buyers) & Escrowed principal; timeout, backing\\
M9 BondedEscrow & Bonded refund (buyer) & Seller bond pool; authorization, binding\\
\bottomrule
\end{tabularx}
\end{table}

\textbf{Versions and environments.} BondedEscrow at commit 76395b4, Fortytwo at 5ebb699, and ERC-8183 (download snapshot without an upstream commit; source hash in the retained archive) ran on local Foundry chains with mock tokens (Forge~1.7.1, solc~0.8.28). x402r contracts (8345776), SDK (bbfec12), and arbiter examples (0b1d94f) ran on local and forked chains with local arbitration substitutes. Auth-Capture used commerce-payments v1.1.0 (6b0a5ef) on Anvil. The EVM Batch tests used x402 commit a9955ae. Solana tests rebuilt payment-channels at 0c07d57 with a verifiable build whose bytes match the mainnet program deployed at slot 431447053, run on a local validator with test mints. Masumi and Cardano facilitator evidence comes from Cardano Preprod. Table~\ref{tab:evidenceindex} gives the retained evidence entry points. Clean replay would require the retained raw archive, including x402r local worktree changes and Auth-Capture external dependencies; those materials are not publicly released with this manuscript.

\section{Selected Case and Evidence Index}\label{app:evidence}
\begin{table}[h]
\caption{Minimum source and output entry points. E = EXP-05-Phase-II, F = x402-RSM-Final-Experimental-Package, G = x402-RSM-Experimental-Gap-Closure, S = Solana-Binary-Provenance-Execution-v2. Archive locations are not claims of fresh replay.}
\label{tab:evidenceindex}
\centering\scriptsize
\setlength{\tabcolsep}{2pt}
\begin{tabularx}{\columnwidth}{@{}lXX@{}}
\toprule
Cases & Recorded source / environment & Archived output entry / limit\\
\midrule
Bonded E05B-01--04 & 76395b4; local mock & E/04\_cases/runs/bonded; tests and balances\\
Fort E05B-01--04 & 5ebb699; local mock & E/04\_cases/runs/fortytwo; role case separate\\
ERC E05B-01--06, L01--05 & snapshot hash c5db4bcd; local mock & E/04\_cases/runs/erc8183; no upstream commit\\
x402r F-01--07 & contracts 8345776; local/Fork & F audit report and test sources; modified worktree\\
Auth-Capture E07C & v1.1.0, 6b0a5ef; Anvil & G/03\_exp07\_auth\_capture; external dependencies\\
Solana six v2 cases & 0c07d57; matched program bytes & \path{S/04_mainnet_binary_local_test}; local accounts\\
Masumi M-02B, M-05 & Preprod; distinct obligations & \path{G/05_masumi_solana_targeted_evidence}; unmatched\\
Live A/B/C & Retained service decisions; testnet/mainnet & Restricted live evidence; B attribution unknown\\
\bottomrule
\end{tabularx}
\end{table}

\textbf{Guarantee properties and classification.} Table~\ref{tab:guarantees} states the examined property or evidence question for each row of Table~\ref{tab:summary}. Most concern one obligation $o$; row~6 distinguishes an established Fortytwo refund pool from conditional ERC-8183 demand, and row~11 separates the three live services. Sources are the systems' own code, README, specifications, or recorded service decisions. \textbf{V}: a stated property is violated. \textbf{D}: the adverse behavior is documented. \textbf{S}: sources conflict. \textbf{G}: an identified recovery property lacks an enforcing mechanism, without a demonstrated promise violation. \textbf{U}: the available rule or evidence does not decide the outcome. These categories support beneficiary binding (rows 1--5), reserve protection (row~6), path preservation (rows 7--9), and attribution (rows 10--11).

\begin{table*}[t]
\caption{Guarantee basis of Table~\ref{tab:summary}. Properties are typed by obligation status and evidence question; source and case-entry keys are summarized here and in Table~\ref{tab:evidenceindex}. Local effects are not production incidents.}
\label{tab:guarantees}
\centering\scriptsize
\setlength{\tabcolsep}{3pt}
\begin{tabularx}{\textwidth}{@{}>{\raggedright\arraybackslash}p{1.9cm}>{\raggedright\arraybackslash}X>{\raggedright\arraybackslash}X>{\raggedright\arraybackslash}p{4.1cm}@{}}
\toprule
Row & Property or evidence question & Source consulted: what it states & Supported interpretation\\
\midrule
1 BondedEscrow & Recipient binding: the seller-authorized claim credits the client who paid. & README, Refund Flow step 5: contract transfers refund to client; \texttt{BondedEscrow.sol} signs commitment and amount, then transfers to \texttt{msg.sender}; E05B-BONDED-01 & V: local buyer-recipient violation under the documented client-refund rule; deployment unestablished\\
2 Fortytwo role & Shared-role release: any \texttt{FACILITATOR\_ROLE} holder can release an escrow and receive its facilitator share. & Tested-version README: stateless payout to any \texttt{FACILITATOR\_ROLE} caller (XF-01) & D: documented shared-role design; no creator-isolation promise\\
3 x402r approval & Refund caller authorization: the tested permissive configuration has no merchant-specific caller check. & Refund precondition is optional and policy-dependent; the tested condition is permissive (F-01) & G: no per-payment approval enforced\\
4 x402r amount & Per-call approval check: the stored signed amount limits each refund call and is not decremented by a successful call. & Signed amount checked per call; no applicable per-call or cumulative policy found (F-02) & U: 120 paid against 100 approved; original 1,000 cap intact\\
5 arbiter & Partial-decision execution: the bridge records the disputed amount but uses amountless \texttt{void}. & Example bridge executes a 400,000 decision through an amountless \texttt{void} (F-07) & D: entire uncaptured amount returned\\
6 Fortytwo; ERC-8183 & Fortytwo: backing for established timeout refunds; ERC-8183: scenario funding for conditional rejection demand. & Fortytwo \texttt{rescueTokens} comment cautions about unowned tokens but has no reserve check (E05B-FORT-01--04); ERC job rejection is conditional (E05B-ERC-01--06) & G: Fortytwo lacks enforced reserve; ERC shows a conditional-demand gap, not an established liability\\
7 x402r plugin & Bound-path failure: after capture, a reverting refund condition blocks the bound Operator and a replacement cannot refund its payment. & Captured payments keep an immutable binding to the old Operator; a replacement does not inherit it (F-05) & G: tested captured-payment path blocked\\
8 Masumi & Worker selection at the checkpoint: a non-null database \texttt{resultHash} excludes the refund-authorized UTxO from the worker query. & Historical Worker predicate and UTxO datum (M-02B, M-05); no versioned promise that every authorized refund is eventually processed & G: observed selection dependency; no promised liveness violation (historical, unmatched)\\
9 Solana channels & Closed payer ATA: the tested implementation redirects the unspent share to treasury; retained documents conflict on the intended rule. & Instruction documentation: fallback and forfeiture to treasury; older state-machine description: conflicting (S v2 cases) & D: treasury redirect as documented; S: conflicting rule\\
10 x402r Denied & Status and settlement can diverge: the tested \texttt{void} pays the payer while request status stays Denied. & \texttt{void} moves funds before the request-status hook; the status guard can leave a request Denied (F-03) & D: funds returned while status stays Denied (no control)\\
11 Live A/B/C & A: referenced payouts verify established claims; B: the candidate transfer lacks allocation to the approved request; C: a paid error has no established refund entitlement. & A: refund promise and authenticated reference; B: conditional reservation and finalized transfer without order link; C: paid HTTP 502 without an applicable refund rule (F live-recovery records) & A: verified; B: attribution unknown; C: eligibility unknown\\
\bottomrule
\end{tabularx}
\end{table*}

\FloatBarrier
\section{Discovery Frame and Path Mapping}\label{app:discovery}
The systems in Table~\ref{tab:systems} come from an archived study registry. Its historical frame held 30 implementation or service paths with IDs C01--C10, X01--X10, and S01--S10. Units S04 and S07 were excluded, leaving 28 paths in 19 canonical groups of related records. Table~\ref{tab:discovery} maps retained paths to their use by category; individual live service-to-registry links are retained only in restricted evidence. A path can inform more than one system comparison. The separate resource census uses two archived discovery feeds frozen on October~15, 2026 (640 resources, 392 after static exclusions, 389 observed).

\emph{Canonical group membership.} The frozen registry groups implementations as bonded (C07), fortytwo (C02), x402r (C03,C04,X03), commerce\_auth (C05,C06,X01), evm\_batch (C01,X02), solana\_channel (C09,C10,X04,X05), cardano\_masumi (X08), masumi\_m (X06), cardano\_facilitator (X07,X09), erc8183 (X10), and inch (C08). The retained S01, S02, S03, S05, S06, S08, S09, and S10 paths each form a separate service group; their names and links to the paid cases remain in restricted records. X08 belongs to one canonical group but also informs the Cardano-facilitator comparison in Table~\ref{tab:discovery}.

\emph{Discovery limit.} The frozen EXP-05 baseline contains 30 paths; the later scope log records the S04/S07 exclusions on October~16, 2026, before the final 28-path view. That timestamp dates the scope change, not the original search. The decision retains both historical records without classifying their outcomes and provides no separate exclusion rationale. The original search sources, terms, dates, pre-registry candidate denominator, and stopping rule are not recoverable from the inspected archive. We therefore make no completeness claim about the x402 recovery ecosystem. This frame is separate from the 640-resource ecosystem discovery frame.

\begin{table}[h]
\caption{The 28 retained registry paths and how each is used. Rows refer to Table~\ref{tab:summary}; individual live service-to-registry links are withheld from this public table.}
\label{tab:discovery}
\centering\scriptsize
\setlength{\tabcolsep}{2pt}
\begin{tabularx}{\columnwidth}{@{}l>{\raggedright\arraybackslash}p{2.3cm}>{\raggedright\arraybackslash}X@{}}
\toprule
Units & System & Use in this paper\\
\midrule
C07 & BondedEscrow & Row 1\\
C02 & Fortytwo & Rows 2, 6\\
C03, C04, X03 & x402r contracts, SDK, arbiter & Rows 3--5, 7, 10; pending/freeze in \S\ref{sec:exec}\\
C05, C06, X01 & Auth-Capture & Funding sources (\S\ref{sec:backing}); App.~\ref{app:supp}\\
C01, X02 & x402 EVM Batch & Nonce coordination (\S\ref{sec:exec})\\
C09, C10, X04, X05 & Solana channels & Row 9; facilitator response (\S\ref{sec:verify})\\
X06, X08 & Masumi & Row 8\\
X07, X08, X09 & Cardano facilitator & Default, masumi, and script modes; no finding\\
X10 & ERC-8183 & Row 6; role cases (App.~\ref{app:supp})\\
C08 & 1inch LOP & External comparison (App.~\ref{app:supp})\\
S01--S03, S05, S06, S08--S10 & Eight service paths & Three contribute four live observations (Table~\ref{tab:live}); five inform payment-response or policy observations only\\
\midrule
S04, S07 & --- & Excluded from the 30-path frame\\
\bottomrule
\end{tabularx}
\end{table}

\FloatBarrier
\section{Construction of Adverse Scenarios}\label{app:scenarios}
\begin{table*}[t]
\caption{Archived case and observation provenance for Table~\ref{tab:coverage}; package labels indicate retained evidence, not initial discovery. Role: A1/A2 act, A3 denotes a fault or state change, and A4 observes; ``--'' marks unclassified observations. E = EXP-05-Phase-II; F = x402r audit and final package; G = gap closure; S = Solana binary provenance. Case and output entry points are in Table~\ref{tab:evidenceindex}.}
\label{tab:scenarios}
\centering\scriptsize
\setlength{\tabcolsep}{3pt}
\begin{tabularx}{\textwidth}{@{}lc>{\raggedright\arraybackslash}X>{\raggedright\arraybackslash}X>{\raggedright\arraybackslash}p{2.9cm}@{}}
\toprule
Case & Role & Recorded action or state & Control: condition changed & Package\\
\midrule
BondedEscrow & A1 & Third party submits the seller-signed claim before the buyer & Buyer submits; relayer submits a buyer-bound claim & E (E05B-BONDED-01--04)\\
Fortytwo backing & A2 & Administrator withdraws backing before timeout refunds & No withdrawal; surplus-only withdrawal; top-up & E (E05B-FORT-01--04)\\
Fortytwo role & A2 & Second \texttt{FACILITATOR\_ROLE} holder releases another escrow & None (documented policy) & Historical record XF-01\\
ERC-8183 funding & A2 & Withdrawal with eight Funded jobs, rejections in a fixed order & Reverse order; two without withdrawal; surplus; top-up & E (E05B-ERC-01--06)\\
ERC-8183 roles & -- & Outsider, evaluator, or provider acts on pending, rejected, or expired jobs & Separate role and state cases & E (L01--L05)\\
x402r F-01/F-02/F-07 & A1/A2 & Non-merchant triggers a refund; repeated calls under one signed amount; partial decision via \texttt{void} & F-02 over-limit call & F (audit)\\
x402r plugin & A3 & Refund plugin reverts after capture & Failure before capture & F (F-05)\\
x402r pending/freeze & -- & Timing and configuration of pending requests & None & F (F-04/F-06)\\
x402r Denied & A4 & \texttt{void} after the request is marked Denied; compare status with fund movement & None (no control) & F (F-03)\\
Auth-Capture & -- & Refund after capture draws on operator liquidity & Before capture: retained funds (configuration also differs) & G (E07C)\\
EVM Batch nonce & -- & Direct refund executes before a signed refund on a shared nonce & Opposite order; re-signing & Test source located; historical run log unresolved\\
Solana channels & A3 & Payer closes its token account before distribution & Account recreated before distribution; other account states & S (v2 cases)\\
Masumi & A3 & Worker database diverges from the on-chain datum & None (historical Preprod records) & G (M-02B, M-05; historical)\\
Live A/B/C & A4 & Verify a refund from receipts, events, balances, and service records & None & F (live recovery)\\
\bottomrule
\end{tabularx}
\end{table*}
\textbf{Scenario provenance.} Table~\ref{tab:scenarios} identifies the retained evidence family, not the first moment a scenario was discovered. The E experimental contract specifies BondedEscrow, Fortytwo, and ERC-8183 obligations and varied conditions before their paired executions. The F x402r audit consolidates earlier reports and maps findings F-01--F-07 to examined cases; live-service records are a separate part of the final package. The G gap plan prioritizes EVM process recovery, Auth-Capture nonce/liquidity controls, and reuse of historical receipts; the Masumi cases remain historical observations. The S follow-up records the binary-provenance and payer-account controls used in its local executions. These records explain the tested comparisons or later evidence gaps, but do not establish how every adverse state was first selected. The active registry holds 40 source-identified cases; Table~\ref{tab:coverage} reports a subset.

\textbf{Construction.} Each retained scenario fixes one obligation or a bounded set sharing a pool at a stated checkpoint, then examines a named path. Controlled adverse runs vary a permitted action by A1 or A2, or a component or account state associated with A3. A4 is a verifier who compares recorded status and fund movement; the live and historical observations are not adverse actions by A4. Where a matched control exists, it changes the submitting party, recipient binding, withdrawal amount, recapitalization, execution order, account state, or failure point within the documented fixture (\S\ref{sec:design}). The six-step assessment procedure (rule, qualification, checkpoint, paths, credit, judgments) was applied retrospectively to the archived cases; it did not generate them.

\textbf{Coverage.} Separately, a historical property matrix assessed 26 recovery properties for each of the 28 paths (728 cells, frozen at version v2-evidence-20261014). The properties cover amount bounds, replay, beneficiary and payment binding, funding, authorization, state, settlement, disputes, cost, and recovery progress. The frozen labels are 15 PASS, 22 FAIL, 51 CONDITIONAL, 622 INCONCLUSIVE (85.4\%), and 18 not applicable. Selected cases link to relevant cells without recoding them; the matrix is not 728 executed validations or an exhaustive enumeration of paths.

\end{document}